\documentclass[aps,pra,reprint,superscriptaddress]{revtex4-2}

\usepackage{graphicx}
\usepackage{bm}
\usepackage{mathtools}
\usepackage{amssymb}
\usepackage{siunitx}
\usepackage{xcolor}
\usepackage{enumitem}
\usepackage{microtype}
\usepackage[colorlinks=true,linkcolor=blue,citecolor=blue,urlcolor=blue]{hyperref}

\newcommand{\ket}[1]{\lvert #1\rangle}

\newcommand{\dd}{\mathrm{d}}

\begin{document}

\title{Wide-Field Aberration Correction via Multi-Plate Representation of Imaging Lenses}

\author{Xing Huang}
\email{xinghuang18@fudan.edu.cn}
\affiliation{Department of Physics, State Key Laboratory of Surface Physics and Key Laboratory of Micro and Nano Photonic Structures (Ministry of Education), Fudan University, Shanghai 200433, China}
\affiliation{Shanghai Key Laboratory of Metasurfaces for Light Manipulation, Shanghai 200433, China}

\author{Dong Wang}
\affiliation{Department of Physics, State Key Laboratory of Surface Physics and Key Laboratory of Micro and Nano Photonic Structures (Ministry of Education), Fudan University, Shanghai 200433, China}
\affiliation{Shanghai Key Laboratory of Metasurfaces for Light Manipulation, Shanghai 200433, China}

\author{Saijun Wu}
\email{saijunwu@fudan.edu.cn}
\affiliation{Department of Physics, State Key Laboratory of Surface Physics and Key Laboratory of Micro and Nano Photonic Structures (Ministry of Education), Fudan University, Shanghai 200433, China}
\affiliation{Shanghai Key Laboratory of Metasurfaces for Light Manipulation, Shanghai 200433, China}

\begin{abstract}
Numerical back-propagation of measured complex optical fields can correct spatially varying aberrations, but requires an accurate and computationally efficient model of the imaging lens. Here, we represent the coherent lens operator using a small number of effective phase plates interleaved with free propagation. Constructed from standard lens-design data, the model requires only low-dimensional \emph{in situ} calibration of experimental alignment and enables efficient wave-optical back-propagation. Numerical studies of high-NA aspheric and plano-convex singlets show that three phase plates accurately reproduce their field-dependent responses. For an $f=\SI{20}{\milli\meter}$ aspheric singlet at $\mathrm{NA}=0.5$ over a $\SI{100}{\micro\meter}$-radius field and an $f=\SI{40}{\milli\meter}$ plano-convex singlet at $\mathrm{NA}=0.1$ over a $\SI{1.5}{\milli\meter}$-radius field, the corrected PSF fidelity exceeds $0.99$, whereas the uncorrected lens fails to achieve this fidelity even on axis. Experimentally, the method compensates strong astigmatic aberrations from the plano-convex singlet and reconstructs the complex field over a \SI{3}{\milli\meter}-wide illuminated region. \emph{In situ} measurement of the lens-free complex wavefront enables reconstruction at the target plane with a bandwidth-matched complex-field fidelity of $0.98$, likely limited by wavefront measurement accuracy.
\end{abstract}

\maketitle

\section{Introduction}
\label{Intro}

Precise optical imaging plays a central role in research ranging from
astronomy~\cite{Rigaut2018a} and medical biology~\cite{Cao2024,Zhang2025}
to ultracold-atom physics~\cite{Bakr2009,Sherson2010a} and atom-based quantum information processing~\cite{Lin2025,Manetsch2025}. In addition to high spatial resolution, many of these applications require a large field of view and high photon-detection efficiency.
These requirements are especially stringent when probing quantum dynamics in ultracold atomic systems in a minimally invasive manner~\cite{Lye2003,Altuntas2026Repeated}, where the measurement should acquire sufficient information while minimally perturbing the quantum states of atoms. While wide-field, high-resolution imaging is conventionally achieved using carefully optimized multi-element lens assemblies~\cite{Bakr2009,Sherson2010a,LaRooij2023}, such systems also introduce additional optical interfaces and associated transmission and scattering losses~\cite{Altuntas2021}.

\begin{figure}[htbp]
  \centering
  \includegraphics[width=\columnwidth]{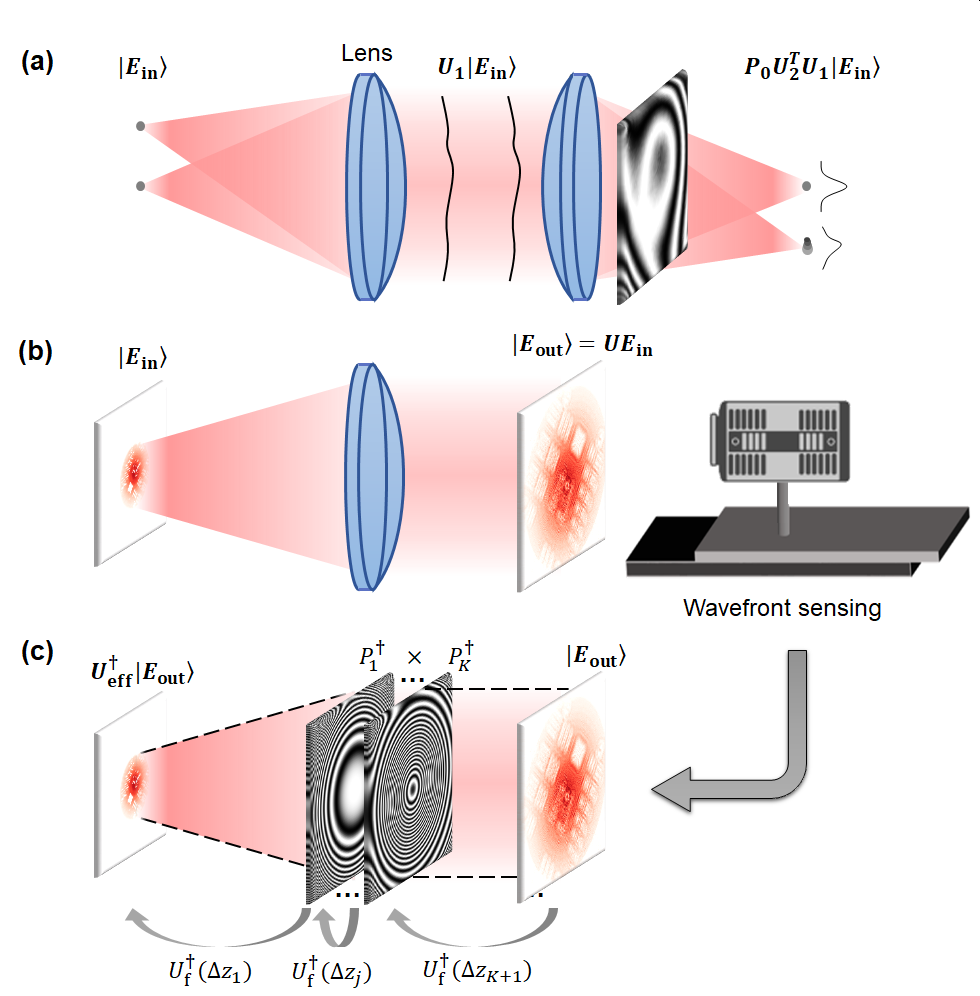}
  \caption{Concept of multi-plane modeling and computational aberration correction. (a): A conventional pupil-plane correction compensates aberrations only within an approximately isoplanatic region. In the proposed approach, the output complex field \(\ket{E_{\mathrm{out}}}=U \ket{E_{\mathrm{in}}}\) is measured in (b), and is back-propagated through a compact multi-plate model \(U_{\mathrm{eff}}\) in (c), obtained from the lens prescription, to reconstruct the original field.}
  \label{Fig_Principle}
\end{figure}

An attractive alternative is to correct the imaging aberrations numerically
after measuring the complex optical field. Let the field at the object plane be
represented by $\ket{E_{\rm in}}$, and let the field after propagation through
an imaging lens be
\begin{equation}
    \ket{E_{\rm out}} = U\ket{E_{\rm in}},
    \label{eq:intro_forward}
\end{equation}
where $U$ denotes the coherent propagation operator between the selected object
and detection planes. If the output wavefront and the lens operator are known,
the object field can be reconstructed by numerically reversing the propagation.
For an approximately lossless optical system, $U$ can be nearly unitary over the measured modes of interest. Adjoint back-propagation then gives
\begin{equation}
    \ket{\widetilde E_{\rm in}}
    =
    U^\dagger\ket{E_{\rm out}}
    =
    U^\dagger U\ket{E_{\rm in}}
    \approx
    \ket{E_{\rm in}}.
    \label{eq:intro_reversal}
\end{equation}
While conventional aberration-correction methods typically rely on shift-invariant point-spread function (PSF), and are therefore restricted to an isoplanatic patch~\cite{Babcock1953,Fried1982} [Fig.~\ref{Fig_Principle}(a)], the numerical back-propagation can, in principle, correct strongly field-dependent aberrations over a substantially larger region.

The practical implementation of back-propagation-based numerical aberration
correction requires two ingredients: an accurate measurement of the output
complex field $\ket{E_{\rm out}}$ (Appendix~\ref{app:holography}) and an
accurate, computationally tractable representation of the lens operator $U$. The latter may, in principle, be represented by a coherent transfer matrix whose columns encode the spatially varying PSF of the imaging system, and such a matrix can be characterized experimentally \emph{in situ}~\cite{Zheng2013a,Kaczorowski2016,Nam2022}. This characterization, however, is resource-intensive. Moreover, the number of spatial modes required to represent $U$ increases rapidly with the spatial field of view (FOV) and angular field of view (AOV), so that storing and repeatedly applying a dense transfer matrix can become computationally prohibitive at large space--bandwidth products~\cite{Mendlovic1997,Lohmann1996}. These considerations motivate a representation that not only captures the field-dependent aberrations of the lens, but also supports efficient numerical propagation of arbitrary coherent fields. Furthermore, since coherent propagation through a lens is largely determined by information already contained in its prescription, including the surface profiles and refractive index, the nominal spatially varying response can be constructed numerically before the experiment to reduce the \emph{in situ} calibration complexity.

In this work, we develop a numerical framework that represents a single lens as a sequence of effective phase plates separated by free-space propagation, using standard lens-design data as input. This multi-plate representation extends the paraxial principal-plane model of a single lens~\cite{GoodmanJosephW} by capturing the spatially and angularly varying imaging response beyond the idealized thin-lens approximation. Compared with a full lens operator, which is typically high-dimensional and computationally cumbersome, the proposed representation provides a compact and propagation-ready description that is naturally compatible with angular spectrum methods~\cite{Kozacki2016, Zhao2022RSASM}. To apply aberration correction, aberrated wavefronts acquired in coherent imaging are numerically propagated backward through the lens using the multi-plate model [Fig.~\ref{Fig_Principle}(b,c)]. By exploiting the available lens prescription and requiring only limited experimental refinement, the method substantially simplifies the correction of strongly field-dependent aberrations over a large FOV.

We provide numerical examples demonstrating a substantial
extension of the diffraction-limited FOV for a high-NA aspheric
lens, as well as substantially improved wide-field reconstruction
accuracy for plano-convex lenses at lower NA. Here, ``wide-field''
refers to FOV: the transverse range of object positions over which
accurate reconstruction is achieved. We experimentally validate the approach by correcting strong astigmatic aberrations introduced by an $f=40~\mathrm{mm}$ plano-convex lens for high-resolution imaging. Combined with recent advances in holographic wavefront sensing~\cite{Zhao2022b, Wang2022b,Huang2025a}, our method reduces the need for additional physical aberration-compensation optics, which may otherwise require multi-element correction assemblies and introduce additional photon loss. Our work therefore provides a promising route toward diffraction-limited wide-field and volumetric imaging~\cite{Huang2025a} with simple singlet lenses~\cite{Altuntas2021}. The technique may be particularly useful for probing quantum systems when measurements must be minimally invasive and prefer high photon collection efficiency~\cite{Bakr2009,Sherson2010a,Lye2003, Altuntas2026Repeated,LaRooij2023}.

\section{The multi-plate model and construction}
\label{sec:pr}

\subsection{The effective lens operator}
\label{sec:pr_principle}

\begin{figure}[htbp]
    \centering
    \includegraphics[width=0.9\columnwidth]{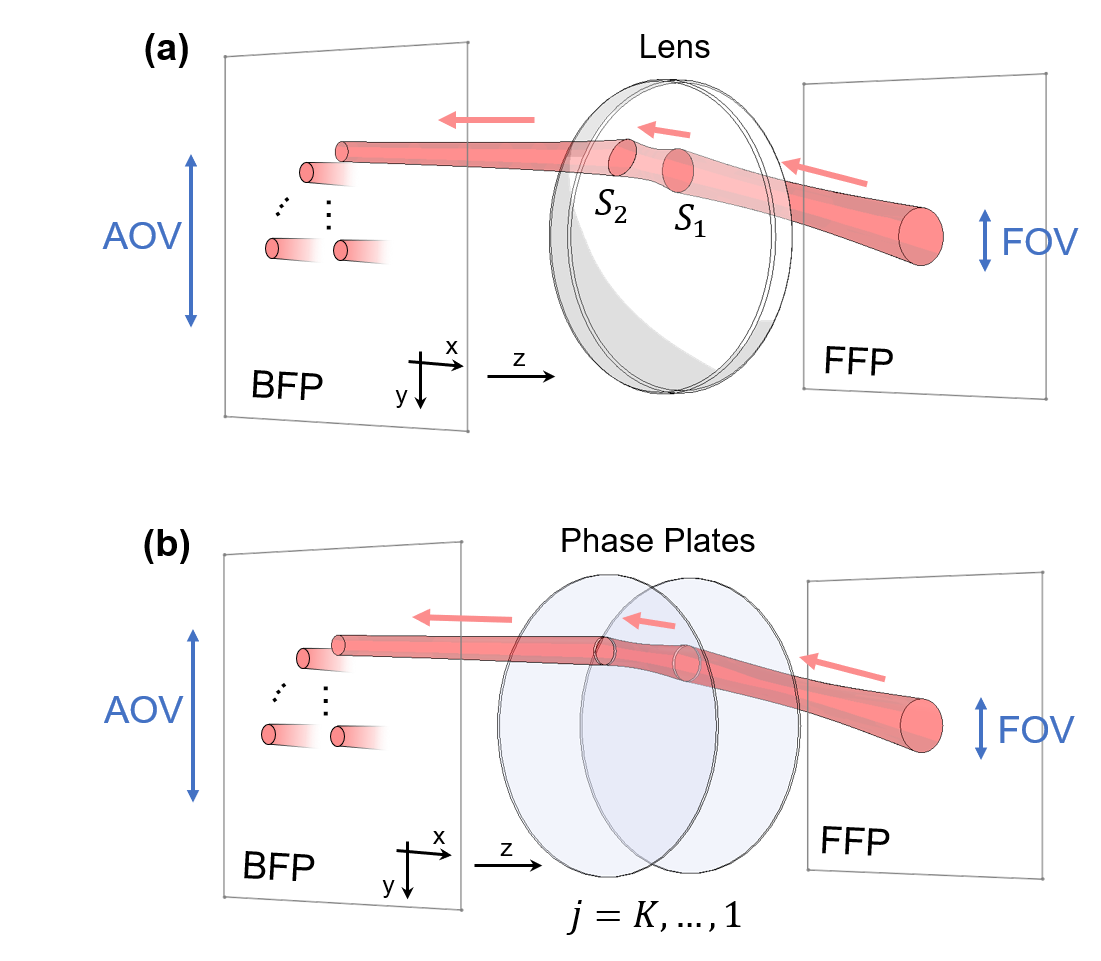}
    \caption{
    Prescription-based construction of the multi-plate lens operator over
    prescribed spatial and angular fields of view (FOV and AOV).
    Gaussian probes $\ket{G_s}$ with different central positions and transverse
    wave vectors sample the required FOV and AOV. Their reference outputs
    $U\ket{G_s}$ are calculated from the lens prescription using
    Rayleigh--Sommerfeld propagation through the physical refractive surfaces
    in (a). The same probes are propagated through the effective model in (b),
    yielding $U_{\rm eff}\ket{G_s}$. The phase profiles and axial positions of
    the plates are optimized by minimizing the mismatch between the two sets of
    output fields. The resulting prescription-derived operator is subsequently
    matched to the experimental geometry through a low-dimensional
    \emph{in situ} pose calibration.
    }
    \label{Fig_RSGS}
\end{figure}

The physical lens is specified by standard prescription
data including the surface profiles and refractive index. As illustrated in Fig.~\ref{Fig_RSGS}(a), we consider a rotationally
symmetric imaging lens bounded by two refractive surfaces, denoted by
$S_1$ and $S_2$. The surface profiles are~\cite{Geary2002}
\begin{equation}
\begin{split}
    z_l(r)
    ={}& z_l(0)
    + \frac{c_l r^2}
    {1+\sqrt{1-(1+\kappa_l)c_l^2r^2}}  \\
    &+ \sum_{m\geq 2} A_{l,2m}r^{2m},
    \qquad l=1,2,
\end{split}
\label{eq:lens_sag}
\end{equation}
where $r=\sqrt{x^2+y^2}$ is the radial coordinate, $c_l=1/R_l$ is the signed surface curvature, $\kappa_l$ is the conic constant, and $A_{l,2m}$ are the higher-order aspheric coefficients. For a spherical surface, $\kappa_l=0$ and $A_{l,2m}=0$.

We describe coherent propagation between an input and an output plane, chosen here as the front focal plane (FFP) and back focal plane (BFP), respectively. Throughout this work, $\ket{E}$ denotes a transverse optical field, $E(x,y)=\langle x,y|E\rangle$ its coordinate representation, and
$I(x,y)=|E(x,y)|^2$ the corresponding intensity.

Denoting the field at the FFP by $\ket{E^{\mathrm{F}}}$, the corresponding field at the BFP is
\begin{equation}
    \ket{E^{\mathrm{B}}}
    =
    U\ket{E^{\mathrm{F}}},
    \label{eq:lens_operator}
\end{equation}
where $U$ is the coherent propagation operator of the physical lens over the spatial and angular bandwidth considered.

Rather than constructing a dense matrix representation of $U$, we approximate
its action using a sequence of $K$ effective phase plates interleaved with
propagation through homogeneous media, as shown in
Fig.~\ref{Fig_RSGS}(b). The phase plates represent the wave-optical action of
the curved or aspheric part of the refractive element, whereas any
plane-parallel glass section is retained explicitly as homogeneous propagation
at the refractive index of the glass. The effective lens operator is written as
\begin{equation}
    U_{\rm eff}
    =
    U_{\mathrm{f}}(\Delta z_{K+1};n_{K+1})
    \prod_{j=1}^{K}
    P_j
    U_{\mathrm{f}}(\Delta z_j;n_j),
    \label{eq:Ueff}
\end{equation}
where the product is ordered with increasing $j$ from right to left.
Here, $P_j$ denotes a phase-modulation operator, acting on the
transverse field as $[P_j E](x,y) = \exp[i\varphi_j(x,y)]E(x,y)$ with $\varphi_j(x,y)$ the real-valued phase profile of the $j$th plate.
$U_{\mathrm{f}}(\Delta z_j;n_j)$ denotes propagation over the distance
$\Delta z_j$ through a homogeneous medium of refractive index $n_j$.
Thus, $n_j=n_0$ for propagation in the ambient medium with index $n_0$, while
$n_j=n_g$ for a segment inside the plane-parallel glass section with index $n_g$.
We set $z_0=z_{\rm FFP}$ and $z_{K+1}=z_{\rm BFP}$, with
$\Delta z_j=z_j-z_{j-1}$ denoting the physical separation between adjacent
planes.

To facilitate construction of $U_{\rm eff}$ in Eq.~\eqref{eq:Ueff} for specific lens and setup, we parametrize $U_{\rm eff}=U_{\rm eff}({\bf p},{\bf q})$ with two sets of parameters. The parameters ${\bf q}$ comprise the axial plate positions
$z_j$ and the coefficients specifying their phase profiles
$\varphi_j(x,y)$. The lens pose is specified by
\begin{equation}
    {\bf p}
    =
    \left(
        \Delta x,\Delta y,\Delta z,\theta_x,\theta_y
    \right),
    \label{eq:posE_parameters}
\end{equation}
where $\Delta x$, $\Delta y$, and $\Delta z$ are the lens translations, and
$\theta_x$ and $\theta_y$ are its tilt angles.

In Sec.~\ref{sec:reference_operator} and Sec.~\ref{sec:search_reduction} we present the methods for evaluating ${\bf q}$ parameters using the lens-design data as input, during which we also set ${\bf p}=0$. Methods for {\it in situ} calibration of the ${\bf p}$ parameters will be presented in Sec.~\ref{sec:alignment}.

\subsection{Sampling the prescription-derived lens response}
\label{sec:reference_operator}

Constructing $U_{\rm eff}$ requires an accurate evaluation of the propagation through the physical lens. Although the lens prescription completely specifies the nominal optical system, directly constructing the full operator $U$ is neither necessary nor computationally practical. Instead, we evaluate its action on a finite set of localized Gaussian fields, $\ket{G_s},~ s=1,\ldots,N_s$, sampled at FFP, with transverse profiles
\begin{equation}
    G_s({\bf r})
    =
    \mathcal N_s
    \exp\!\left[
        -\frac{|{\bf r}-{\bf r}_s|^2}{W_s^2}
    \right] \times
    \exp\!\left(i {\bf k}_{\perp,s}\cdot {\bf r}\right).
\label{eq:training_fields}
\end{equation}
Here, ${\bf r}_s$ and ${\bf k}_{\perp,s}$ denote the central position and
transverse wave vector of the $s$th Gaussian field, respectively.

The propagation of each Gaussian beam helps to characterize the lens response around its ${\bf r}_s$ and ${\bf k}_{\perp,s}$.
We obtain $\ket{E_s^{\mathrm{B}}} = U\ket{G_s}$ with scalar
Rayleigh--Sommerfeld propagation (Appendix~\ref{app:rs}) through the two refractive surfaces:
\begin{equation}
    \ket{E_s^{\mathrm{B}}}
    =
    U_{\mathrm{BFP},S_2}
    U_{S_2,S_1}
    U_{S_1,\mathrm{FFP}}
    \ket{G_s}.
    \label{eq:referencE_propagation}
\end{equation}
The surface profiles, refractive index, thickness, and propagation geometry
are incorporated into the corresponding surface-to-surface propagators. The transverse extents of Gaussian beams at each lens interface are set to be small enough according to the waist parameter $W_s$ to facilitate the Rayleigh--Sommerfeld integration.

On the other hand, for each $\ket{G_s}$, the effective
output field is
\begin{equation}
    \ket{\widetilde E_s^{\mathrm{B}}}
    =
    U_{\rm eff}({\bf p}=0,{\bf q})\ket{G_s},
    \label{eq:reference_effective_fields}
\end{equation}
Their normalized complex
overlap is
\begin{equation}
    \gamma_s({\bf q})
    =
    \frac{
        \langle E_s^{\mathrm{B}}|\widetilde E_s^{\mathrm{B}}\rangle
    }{
        \sqrt{
        \langle E_s^{\mathrm{B}}|E_s^{\mathrm{B}}\rangle
        \langle\widetilde E_s^{\mathrm{B}}|\widetilde E_s^{\mathrm{B}}\rangle
        }
    }.
    \label{eq:complex_overlap}
\end{equation}
where the inner product denotes the standard complex-vector inner product after flattening the two-dimensional field distributions.

We obtain the effective operator
$U_{\rm eff}({\bf p}=0,{\bf q}_{\rm opt})$
with optimized parameters ${\bf q}_{\rm opt}$ by minimizing the
phase-sensitive normalized field mismatch:
\begin{equation}
    \mathcal{L}({\bf q})
    =
    \sum_{s=1}^{N_s}
    w_s
    \left|1-\gamma_s({\bf q})\right|^2 ,
    \label{eq:optimization_cost}
\end{equation}
where $w_s$ accounts for the relative importance of different sampled
positions and incident angles. Since conventional imaging lenses exhibit
smooth variations of their optical response over the input spatial--angular
phase space, a sparse set of Gaussian basis states is sufficient to
characterize $U_{\rm eff}$ over a prescribed AOV and FOV. The sampling points
$(\mathbf{r}_s,\mathbf{k}_{\perp,s})$
are therefore selected within the spatial--angular bandwidth of interest.

It is important to emphasize that maximizing the complex overlap
$\gamma_s$ simultaneously optimizes both the amplitude and phase of
the effective transformation over the sampled optical phase space.
Moreover, the smooth phase-space variation of the lens response enables
an accurate few-plate representation, allowing the effective model to
describe arbitrary input fields within the prescribed AOV and FOV, beyond
the Gaussian fields during the optimization.

\subsection{Effective one-dimensional model}
\label{sec:search_reduction}

For the rotationally symmetric lenses considered here, we choose radial phase profiles
\begin{equation}
    \varphi_j(r)
    =
    \sum_{n}
    c_{j,n}Z_n^0\!\left(\frac{r}{a_j}\right),
    \label{eq:phase_zernike}
\end{equation}
where $Z_n^0$ denotes a rotationally symmetric Zernike polynomial of order $n$ and $a_j$ is the radial normalization scale. Rotational symmetry reduces the parameter-search complexity but is not required by the multi-plate representation.

To further reduce the computational cost of the parameter search, we choose a representative meridional plane containing the optical axis and denote its transverse coordinate by $x$. The orthogonal transverse coordinate $y$ lies along the sagittal direction. The centers and transverse wave vectors of the
Gaussian probes sample the required FOV and AOV within the meridional plane, while the probes remain tightly confined along $y$ at the refractive interfaces.

When the probe is sufficiently narrow along $y$ compared with the local radii of curvature of the lens surfaces, the surface profiles and accumulated optical phase vary only weakly across the probe in this direction. For a lens of moderate thickness, propagation of each probe can therefore be approximated by an effective one-dimensional model along $x$. The corresponding plate phase is
\begin{equation}
    \varphi_j^{\mathrm{1D}}(x)
    =
    \sum_{n}
    c_{j,n}Z_n^0\!\left(\frac{|x|}{a_j}\right).
    \label{eq:one_dimensional_phase}
\end{equation}
As in Tables~\ref{tb:AL3}--\ref{tb:LA1}, it typically suffices to restrict even $n$ up to 6$^{\rm th}$ or 8$^{\rm th}$ order for the optimization. The phase coefficients $c_{j,n}$ and plate positions $z_j$ are first optimized
using
\begin{equation}
    \ket{E_s^{\mathrm{B},\mathrm{1D}}}
    =
    U^{\mathrm{1D}}\ket{G_s^{\mathrm{1D}}},
    \quad
    \ket{\widetilde E_s^{\mathrm{B},\mathrm{1D}}}
    =
    U_{\rm eff}^{\mathrm{1D}}\ket{G_s^{\mathrm{1D}}}.
    \label{eq:one_dimensional_model}
\end{equation}
The optimization results are then transferred to the full two-dimensional radial
profiles, simply by applying the optimal $c_{j,n}$ and $z_j$ obtained from the 1D model to Eq.~\eqref{eq:phase_zernike}. This effective one-dimensional model greatly accelerates the
phase-plate parameter search by reducing the computational cost of minimizing
Eq.~\eqref{eq:optimization_cost}.

\subsection{\emph{In situ} calibration and numerical back-propagation}
\label{sec:alignment}

With the prescription-derived plate parameters ${\bf q}_{\rm opt}$ fixed, the effective operator for a particular experimental setup is written as $U_{\rm eff}({\bf p})\equiv
U_{\rm eff}({\bf p},{\bf q}_{\rm opt})$, where ${\bf p}$ describes the lens position and orientation (Eq.~\eqref{eq:posE_parameters}). These pose parameters are calibrated \emph{in situ} using a reference sample.

For a measured output field $\ket{E_{\rm out}}$, the reconstructed input field is
\begin{equation}
    \ket{\widetilde E_{\rm in}({\bf p})}
    =
    U_{\rm eff}^{\dagger}({\bf p})
    \ket{E_{\rm out}}.
    \label{eq:aligned_reconstruction}
\end{equation}
The complete complex reference field need not be known. It is sufficient to know a characteristic feature of the reference sample, such as its intensity distribution, phase profile, or spatial support, and to optimize ${\bf p}$ by matching the corresponding feature of the reconstructed field~\cite{Huang2025a}.

Taking the reference intensity $I_{\rm ref}(x,y)$ as example. Defining $\widetilde I_{\rm in}(x,y;{\bf p})
=|\widetilde E_{\rm in}(x,y;{\bf p})|^2$, the intensity similarity is
\begin{equation}
    s_I({\bf p})
    =
    \frac{
        \langle I_{\rm ref},
        \widetilde I_{\rm in}({\bf p})\rangle
    }{
        \|I_{\rm ref}\|
        \|\widetilde I_{\rm in}({\bf p})\|
    },
    \label{eq:alignment_similarity}
\end{equation}
where the inner product between the intensity data matrices is evaluated over the calibration region. The
calibrated pose is obtained by maximizing $s_I({\bf p})$. Transverse and axial
translations are implemented through coordinate shifts and propagation
distances, respectively, while small lens tilts are represented by transverse
phase gradients.

Residual departures from the nominal prescription can, when necessary, be included through additional phase-profile parameters $\delta{\bf q}$ calibrated jointly with ${\bf p}$. These corrections need not preserve rotational symmetry, as discussed in Sec.~\ref{sec:limitations}. In the present work, we set $\delta{\bf q}=0$ and adjust only the five lens-pose parameters.

After calibration, arbitrary measured complex fields are back-propagated using
$U_{\rm eff}^{\dagger}\equiv U_{\rm eff}^{\dagger}({\bf p}_{\rm opt},{\bf q}_{\rm opt})$.

\section{Numerical validation}
\label{sec:example}

\subsection{Evaluation procedure}
\label{sec:evaluation}

To evaluate the effective operator beyond the individual Gaussian probes used
during optimization, we construct a diffraction-limited coherent point-spread
field centered at the transverse position ${\bf d}$. It is formed by
coherently summing Gaussian wave packets whose transverse wave vectors fill a
circular pupil:
\begin{equation}
    \ket{E^{\mathrm{F}}({\bf d})}
    \propto
    \sum_{|{\bf k}_\perp|<k_0\mathrm{NA}}
    \ket{G({\bf d};{\bf k}_\perp)},
    \label{eq:test_point}
\end{equation}
where $k_0=2\pi/\lambda$.

We first characterize the aberration of the physical lens relative to an
aberration-free Fourier lens. The field transmitted through the physical lens
is back-propagated through the ideal operator:
\begin{equation}
    \ket{E_{\rm lens}^{\mathrm{F}}({\bf d})}
    =
    U_{\rm ideal}^{\dagger}
    U\ket{E^{\mathrm{F}}({\bf d})}.
    \label{eq:lens_reconstruction}
\end{equation}
Here, $U_{\rm ideal}$ describes the ideal position--angle mapping between the
front and back focal planes, including the coordinate scaling and deterministic
phase factors associated with the chosen field convention. This ideal
Fourier-lens mapping is not inherently restricted to the paraxial regime. If
the physical lens were aberration free, such that
$U=U_{\rm ideal}$ over the optical modes of interest,
Eq.~\eqref{eq:lens_reconstruction} would reproduce the input field.

Using the same definition as in Eq.~\eqref{eq:complex_overlap}, the normalized
complex overlap between the ideal point-spread field and the physical-lens
reconstruction is
\begin{equation}
    \gamma_{\rm lens}({\bf d})
    =
    \frac{
        \langle E^{\mathrm{F}}({\bf d})|E_{\rm lens}^{\mathrm{F}}({\bf d})\rangle
    }{
        \sqrt{
            \langle E^{\mathrm{F}}({\bf d})|E^{\mathrm{F}}({\bf d})\rangle
            \langle E_{\rm lens}^{\mathrm{F}}({\bf d})
            |E_{\rm lens}^{\mathrm{F}}({\bf d})\rangle
        }
    }.
    \label{eq:lens_complex_overlap}
\end{equation}
The lens PSF fidelity and phase deviation are
\begin{equation}
    F_{\rm lens}({\bf d})
    =
    |\gamma_{\rm lens}({\bf d})|^2,
    \quad
    \phi_{\rm lens}({\bf d})
    =
    \arg[\gamma_{\rm lens}({\bf d})].
    \label{eq:lens_metrics}
\end{equation}
These quantities characterize the departure of the physical-lens PSF from the
ideal Fourier-lens response.

We then reconstruct the same field by adjoint propagation through the
multi-plate model:
\begin{equation}
    \ket{E_{\rm corr}^{\mathrm{F}}({\bf d})}
    =
    U_{\rm eff}^{\dagger}
    U\ket{E^{\mathrm{F}}({\bf d})}.
    \label{eq:corrected_field}
\end{equation}
The corresponding normalized complex overlap is
\begin{equation}
    \gamma_{\rm corr}({\bf d})
    =
    \frac{
        \langle E^{\mathrm{F}}({\bf d})|E_{\rm corr}^{\mathrm{F}}({\bf d})\rangle
    }{
        \sqrt{
            \langle E^{\mathrm{F}}({\bf d})|E^{\mathrm{F}}({\bf d})\rangle
            \langle E_{\rm corr}^{\mathrm{F}}({\bf d})
            |E_{\rm corr}^{\mathrm{F}}({\bf d})\rangle
        }
    }.
    \label{eq:corrected_complex_overlap}
\end{equation}
The corrected PSF fidelity and residual phase are
\begin{equation}
    F_{\rm corr}({\bf d})
    =
    |\gamma_{\rm corr}({\bf d})|^2,
    \quad
    \phi_{\rm corr}({\bf d})
    =
    \arg[\gamma_{\rm corr}({\bf d})].
    \label{eq:corrected_metrics}
\end{equation}
The fidelity $F_{\rm corr}$ is
insensitive to an overall phase offset of each reconstructed
PSF. The residual phase $\phi_{\rm corr}$ therefore provides
complementary information needed to assess coherent
reconstruction across the field.

\subsection{High-NA aspheric lens}
\label{sec:asphere}

We first consider a commercial aspheric singlet with focal length
$f=\SI{20}{\milli\meter}$ (Thorlabs AL2520H), evaluated at
$\mathrm{NA}=0.5$. The effective operator is represented by three phase
plates: one near the FFP and two near the principal plane (Table~\ref{tb:AL3}).
The plate near the FFP mainly captures the field-dependent overall phase, whereas the plates near the principal plane reproduce the evolving spatial structure of the coherent field.

\begin{figure}[htbp]
    \centering
    \includegraphics[width=\columnwidth]{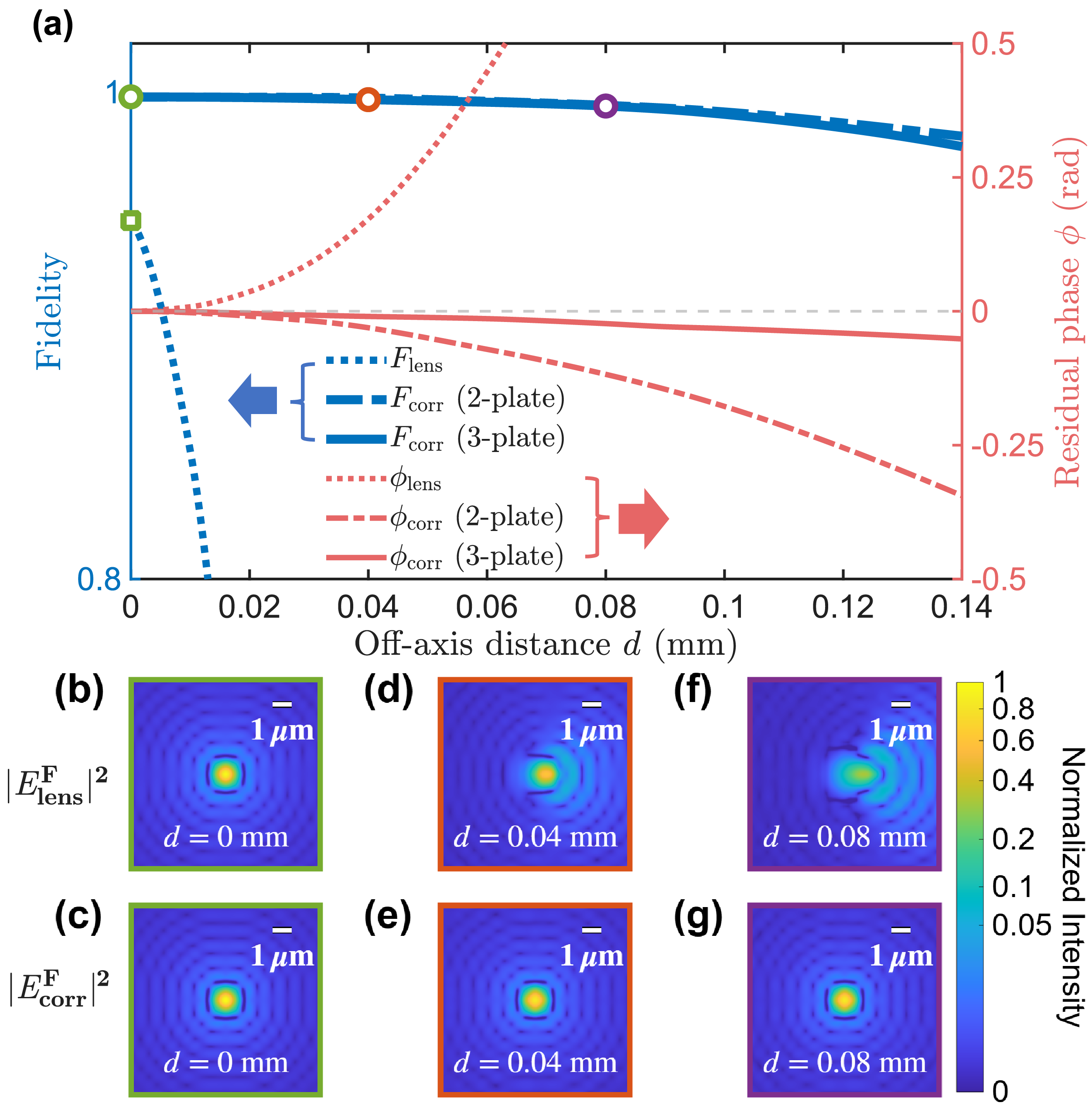}
    \caption{
    Numerical validation for the Thorlabs AL2520H aspheric lens at
    $\mathrm{NA}=0.5$. (a) shows the lens PSF fidelity and phase
    deviation, $F_{\rm lens}$ and $\phi_{\rm lens}$, and the corrected PSF fidelity and residual phase, $F_{\rm corr}$ and $\phi_{\rm corr}$, obtained using $2$-plate and $3$-plate models. The 2- and 3-plate PSF-fidelity curves nearly overlap,
    while their residual phases reveal the improvement provided
    by the 3-plate model. (b)--(g) compare representative reconstructed intensity distributions,
    $|E_{\rm lens}^{\mathrm{F}}|^2$ and $|E_{\rm corr}^{\mathrm{F}}|^2$, at selected off-axis
    positions. The physical-lens reconstruction deteriorates rapidly away
    from the optical axis, whereas the $3$-plate model preserves a compact diffraction-limited field throughout the evaluated range. Intensities are displayed as $I^{0.3}$ to reveal weak aberration features.
    }
    \label{Fig_SimuResult_Asphere}
\end{figure}

Figure~\ref{Fig_SimuResult_Asphere} compares the physical-lens reconstruction
defined by Eq.~\eqref{eq:lens_reconstruction} with the corrected reconstruction
obtained using the 2-plate and 3-plate models in Eq.~\eqref{eq:corrected_field}. The
asphere produces a compact on-axis field, but its complete coherent response
is not identical to that of the ideal Fourier-lens operator. Consequently, the
lens PSF fidelity is $F_{\rm lens}\simeq0.94$ on axis, mainly because of weak
diffractive fringes outside the central lobe. This does not necessarily
contradict a central-spot-based diffraction-limited specification, but it
reveals a coherent-field mismatch that is relevant to faithful imaging,
particularly when high fidelity must be maintained over an extended FOV.

As the object is displaced from the optical axis, the physical-lens response
changes rapidly: the lens PSF fidelity falls below $0.9$ at a displacement of
approximately $\SI{5}{\micro\meter}$. In contrast, the corrected PSF fidelity
remains above $0.99$ throughout the evaluated $\SI{100}{\micro\meter}$ off-axis displacement, while the residual phase satisfies $|\phi_{\rm corr}|\lesssim\SI{35}{\milli\radian}$. The representative intensity distributions in Fig.~\ref{Fig_SimuResult_Asphere} further show that the 3-plate reconstruction suppresses both the weak on-axis residual structure and the more pronounced field-dependent distortion away from the optical axis.

Notably, the 2-plate model in Fig.~\ref{Fig_SimuResult_Asphere}(a)
already achieves high PSF fidelity, but retains a larger
field-dependent phase error. For this model, both optimized
plates lie near the lens and reproduce the PSF profile well
over the evaluated FOV. The 3-plate model, which also
includes a plate near the FFP, substantially reduces the
residual phase while maintaining high PSF fidelity, thereby
improving the full complex-field reconstruction.

The 3-plate model therefore maintains $F_{\rm corr}>0.99$
over the $100~\mu\mathrm{m}$-radius field considered above,
whereas the lens PSF fidelity does not reach this value even on axis. At the common fidelity
threshold $F=0.9$, $F_{\rm lens}$ crosses the threshold near
$d=\SI{5}{\micro\meter}$. An extended calculation shows that
$F_{\rm corr}$ remains above the same threshold up to at least
$d=\SI{200}{\micro\meter}$ where $|\phi_{\rm corr}|\sim0.1~\mathrm{rad}$, beyond the range displayed in
Fig.~\ref{Fig_SimuResult_Asphere}. For a comparable two-dimensional field
geometry, this corresponds to an increase of more than three orders of magnitude in usable field area.

\subsection{Plano-convex spherical lens}
\label{sec:sphere}

We next consider a plano-convex spherical singlet with focal length
$f=\SI{40}{\milli\meter}$ (Thorlabs LA1422), evaluated initially at
$\mathrm{NA}=0.1$. In contrast to the aspheric lens, the plano-convex singlet
exhibits substantial spherical aberration even on axis, together with strongly
field-dependent off-axis aberrations.

\begin{figure}[htbp]
    \centering
    \includegraphics[width=\columnwidth]{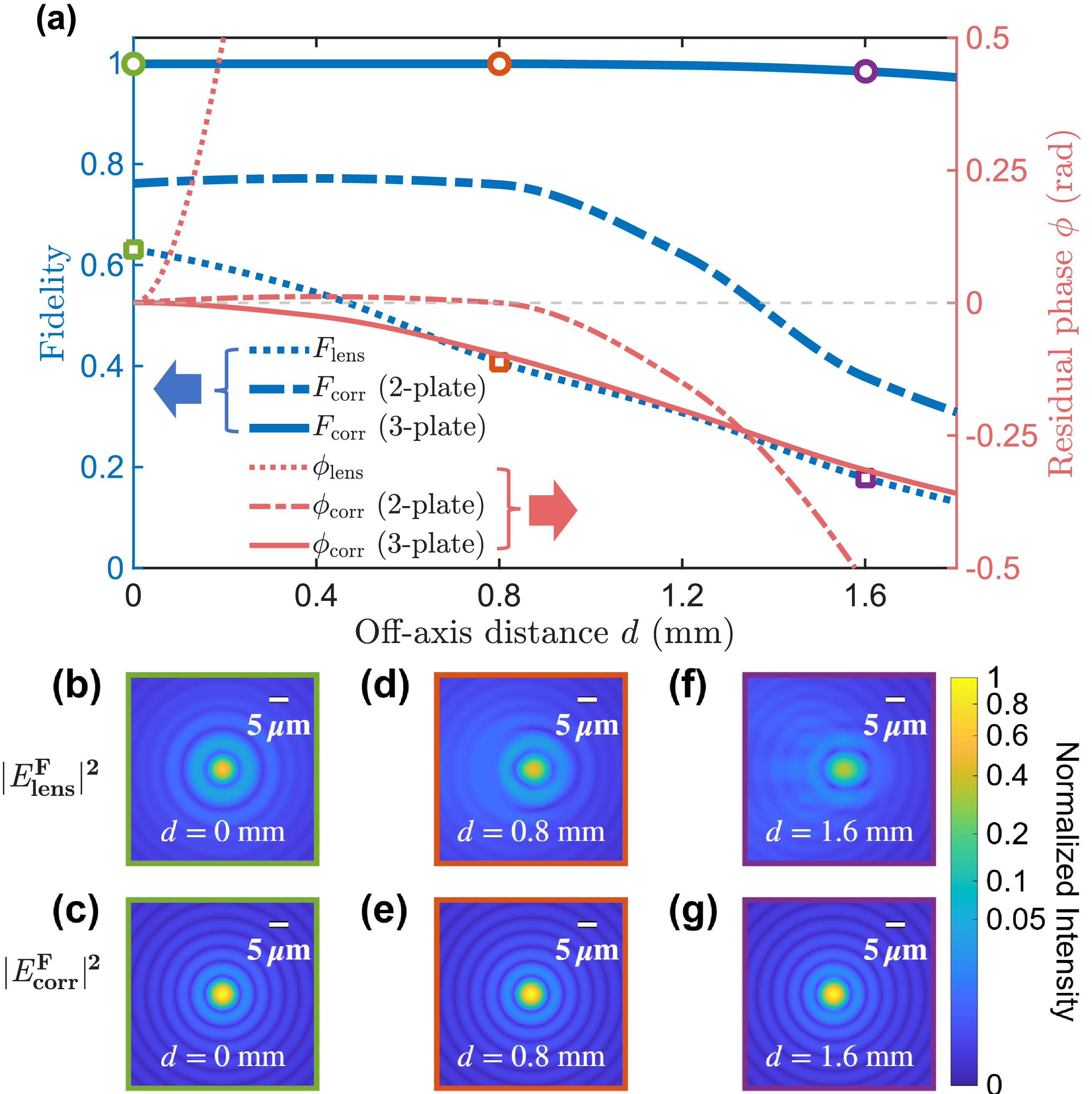}
    \caption{
    Numerical validation for the Thorlabs LA1422 plano-convex lens at
    $\mathrm{NA}=0.1$. (a) shows the lens PSF fidelity and phase deviation, $F_{\rm lens}$ and $\phi_{\rm lens}$, and the corrected PSF fidelity and residual phase, $F_{\rm corr}$ and $\phi_{\rm corr}$, obtained using the $2$-plate and $3$-plate models. (b)--(g) compare representative reconstructed intensity distributions,
    $|E_{\rm lens}^{\mathrm{F}}|^2$ and $|E_{\rm corr}^{\mathrm{F}}|^2$, at selected off-axis
    positions. Back-propagation through the aberration-free Fourier-lens
    operator reveals strong on-axis spherical aberration and field-dependent distortion, whereas the 3-plate operator recovers a compact and nearly position-independent field over millimeter-scale displacements.
    }
    \label{Fig_SimuResult_Sphere}
\end{figure}

As shown in Fig.~\ref{Fig_SimuResult_Sphere}, these aberrations produce a low
lens PSF fidelity and pronounced distortions of the reconstructed field. After
back-propagation through the 3-plate model (Table~\ref{tb:LA3}), the corrected PSF fidelity
remains above $0.99$ for off-axis displacements up to approximately
$\SI{1.5}{\milli\meter}$, while
$|\phi_{\rm corr}|$ remains below approximately $0.3$~rad. The representative
intensity distributions further show that both the on-axis spherical
aberration and the field-dependent distortions are strongly suppressed.

For comparison, Fig.~\ref{Fig_SimuResult_Sphere}(a) also
shows the 2-plate reconstruction. Unlike the aspheric case,
the optimized 2-plate model here places one plate near the FFP
and the other near the lens (Table~\ref{tb:LA2}).
Although it improves the fidelity relative to the physical-lens
response, substantial mismatch remains and increases toward
the edge of the field. Increasing $K$ from two to three substantially improves the corrected fidelity over the evaluated FOV.

Further increasing the numerical aperture enlarges the transmitted spatial bandwidth
but also increases the complexity of the aberrated lens response. In a
separate calculation at $\mathrm{NA}=0.2$, the corrected PSF fidelity
decreases from above $0.99$ to $0.8\sim 0.9$ across the evaluated FOV. The 3-plate model therefore continues to
suppress the field dependence of the aberrations at the higher NA, while the
larger bandwidth provides correspondingly finer spatial resolution,
consistent with the experimental reconstructions in
Figs.~\ref{Fig_ExpResult}(d) and \ref{Fig_ExpResult}(g).

\section{Experimental demonstration}
\label{sec:exp}

\begin{figure}[htbp]
    \centering
    \includegraphics[width=\columnwidth]{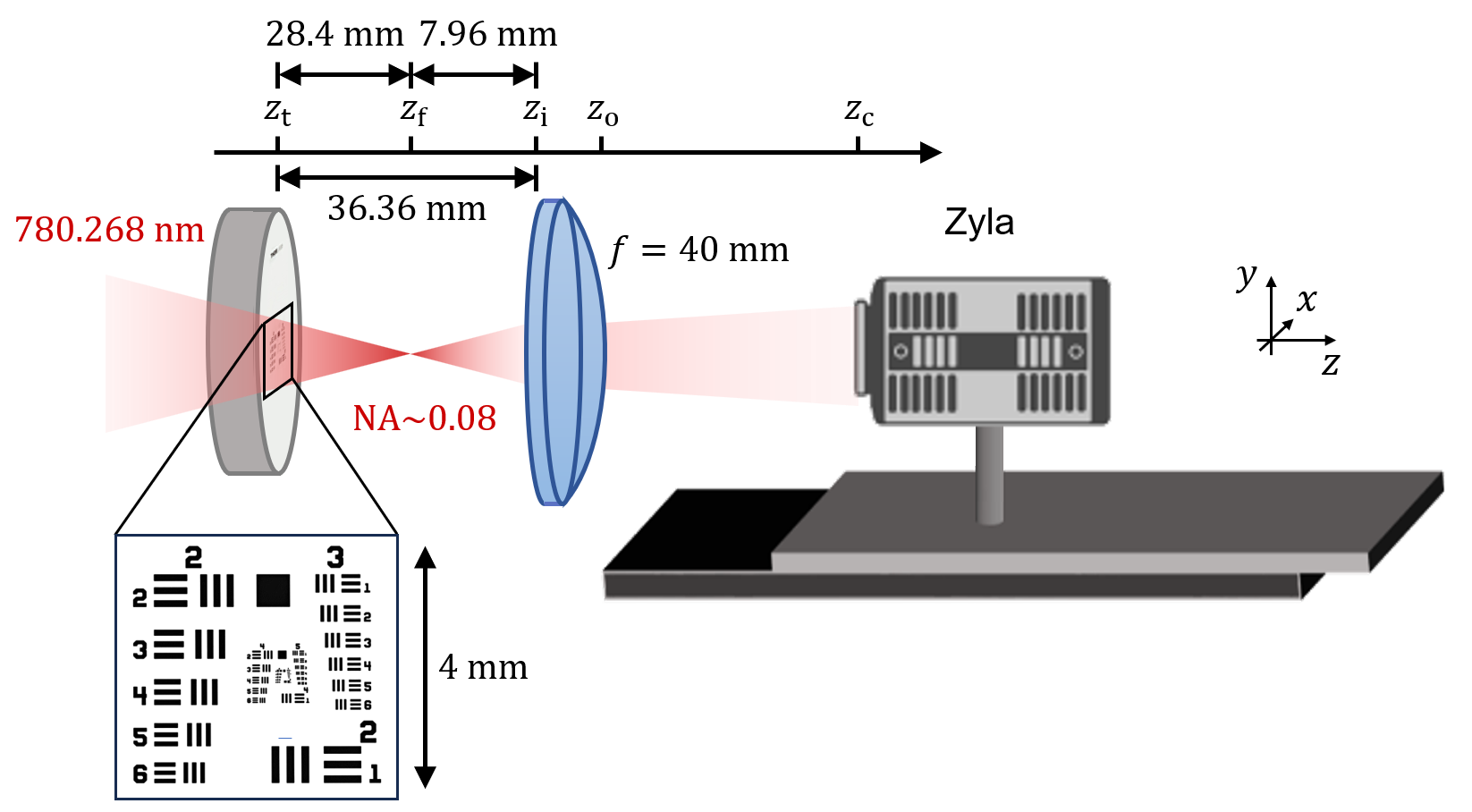}
    \caption{
    Experimental setup. A resolution target is illuminated by a converging
    beam at $\lambda=\SI{780.268}{\nano\meter}$ with
    $\mathrm{NA}\simeq0.08$. The target is located
    $\SI{28.4}{\milli\meter}$ before the probe focus, and a Thorlabs LA1422
    plano-convex lens is placed $\SI{36.36}{\milli\meter}$ behind the target.
    A translated CMOS camera records axial stacks of intensity distributions for lens-free and lens-assisted complex-field retrieval.
    }
    \label{Fig_ExpSetup}
\end{figure}

\subsection{Optical setup and complex-field retrieval}
\label{sec:exp_setup}

Figure~\ref{Fig_ExpSetup} shows the experimental setup. A
$\SI{4}{\milli\meter}$-wide resolution target (Thorlabs R1DS1P) is illuminated
by a converging beam at wavelength
$\lambda=\SI{780.268}{\nano\meter}$. An iris clips an overfilling Gaussian
beam to form an approximately uniform circular pupil, corresponding to a
target-side illumination numerical aperture of
$\mathrm{NA}\simeq0.08$. The target is positioned
$\SI{28.4}{\milli\meter}$ before the beam focus. A Thorlabs LA1422
plano-convex lens is placed $\SI{36.4}{\milli\meter}$ behind the target,
close to the nominal front-focal geometry (The precise lens position is obtained by refining $s_I(\mathbf{p})$, as detailed in Sec.~\ref{sec:alignment}). Intensity distributions are recorded at multiple axial positions using an Andor Zyla 5.5 camera mounted on a precision translation stage.

The present framework is compatible with single-shot complex-field readout. As described in Appendix~\ref{app:holography}, the incident probe wavefront can first be precharacterized from multi-plane intensity measurements using a Gerchberg--Saxton algorithm~\cite{Wang2022b}. Once this probe field is known, the modification produced by a localized sample can be reconstructed from a single-shot intensity measurement using the precharacterized field together with suitable
sample constraints~\cite{Huang2025a}.

In the present experiment, multi-plane phase retrieval is used for both the pre-characterization and the independent validation of the lens model. With the
lens removed, intensities are recorded at 11 equal-spaced camera positions $z_{\mathrm{c}}$, with the camera-target distances
$L=z_{\mathrm{c}}-z_{\mathrm{t}}$ varying between 53~mm and 103~mm. At each position, 100 camera frames are averaged. The multi-plane
Gerchberg--Saxton procedure retrieves the field at the target plane. This lens-free field, denoted by $\ket{E_{\rm ref}}$, provides the experimental reference. The amplitude $|E_{\rm ref}|$ is shown in
Fig.~\ref{Fig_ExpResult}(a).

The plano-convex lens is then inserted, and a second multi-plane data set is recorded over $73~{\rm mm}\leq L \leq 133~{\rm mm}$. The same phase-retrieval procedure yields the lens-output field
$\ket{E_{\rm out}}$. The target-plane field is reconstructed by numerical back-propagation through the calibrated multi-plate operator,
\begin{equation}
    \ket{E_{\rm corr}}
    =
    U_{\rm eff}^{\dagger}\ket{E_{\rm out}}.
\label{eq:experimental_reconstruction}
\end{equation}
The phase profiles and inter-plate separations of $U_{\rm eff}$ are fixed by the lens prescription. Only the five pose parameters in
Eq.~\eqref{eq:posE_parameters} are calibrated experimentally using the
intensity-similarity procedure described in Sec.~\ref{sec:alignment}.

The spatial bandwidth recoverable from a multi-plane phase-retrieval data set is limited by the common bandwidth supported by its measured intensity distributions. Referred to the target plane, the lens-free data set has an effective collection numerical aperture of approximately $\mathrm{NA}_{\rm ref}\simeq0.08$, close to that of the incident converging probe. The plano-convex lens collects a wider target-side angular spectrum and maps it into the camera aperture, giving the lens-assisted reconstruction an effective numerical aperture of approximately $\mathrm{NA}_{\rm lens}\simeq0.2$.

\subsection{Comparison of 1-, 2-, and 3-plate models}
\label{sec:exp_comparison}

\begin{figure}[htbp]
    \centering
    \includegraphics[width=\columnwidth]{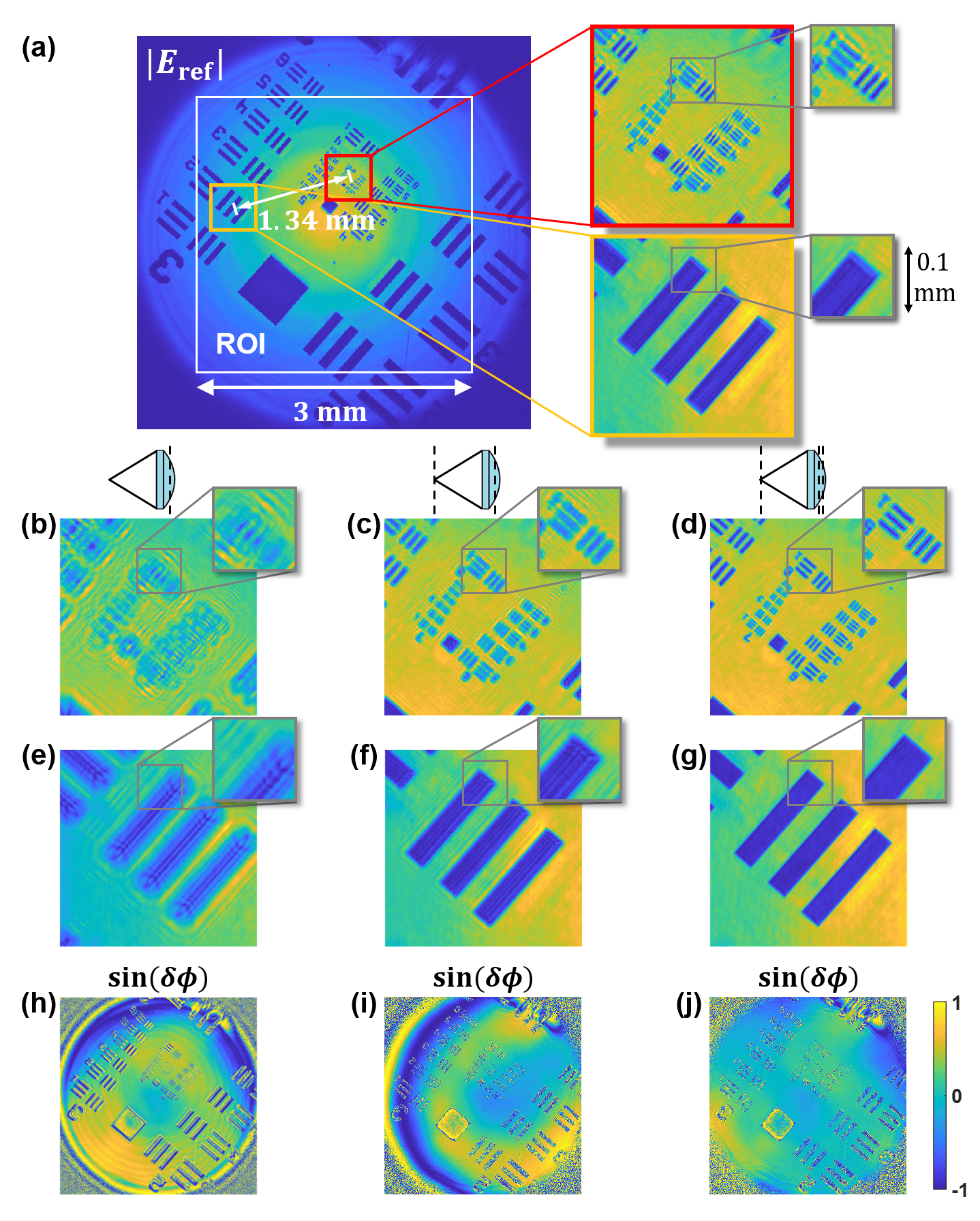}
    \caption{
    Experimental reconstruction of the target-plane complex field.
    (a) Reference amplitude $|E_{\rm ref}|$, independently retrieved with the
    lens removed. The red boxes identify central and off-axis regions separated
    by $\SI{1.34}{\milli\meter}$; enlarged views and insets show representative
    resolution features in the two regions.
    (b)--(d) Reconstructed amplitudes in the central region using 1-, 2-,
    and 3-plate models, respectively.
    (e)--(g) Corresponding reconstructions in the off-axis region. The insets
    magnify the same selected features for direct comparison.
    (h)--(j) Phase residuals
    $\sin(\delta\phi)$ for the 1-, 2-, and 3-plate models, respectively,
    where
    $\delta\phi=\arg(E_{\rm corr}E_{\rm ref}^{*})$.
    The 1- and 2-plate models retain pronounced spatially varying errors,
    whereas the 3-plate model substantially improves both the amplitude
    and phase reconstruction over the $\SI{3}{\milli\meter}$ region of interest (ROI) within the illuminated field. The displayed amplitudes retain the full lens-assisted bandwidth
    ($\mathrm{NA}\simeq0.2$), whereas the normalized complex-field overlaps are evaluated after both fields are restricted to their common bandwidth ($\mathrm{NA}\simeq0.08$).
    }
    \label{Fig_ExpResult}
\end{figure}

We compare effective models containing one, two, and three phase plates. The independently retrieved lens-free field is shown in Fig.~\ref{Fig_ExpResult}(a), with two regions separated by $\SI{1.34}{\milli\meter}$. Their reconstructed amplitudes are shown in Figs.~\ref{Fig_ExpResult}(b)--(d) and \ref{Fig_ExpResult}(e)--(g), respectively. The single-plate model (Table~\ref{tb:LA1}) recovers the overall target pattern but leaves substantial blur and field-dependent distortion, while the 2-plate model (Table~\ref{tb:LA2}) provides partial improvement. The 3-plate model (Table~\ref{tb:LA3}) reproduces the fine features in both regions. The corresponding phase-residual maps, displayed as $\sin(\delta\phi)$ in Figs.~\ref{Fig_ExpResult}(h)--(j), show the same progressive improvement.

The displayed lens-assisted reconstructions retain their full target-referred spatial bandwidth, corresponding to $\mathrm{NA}_{\rm lens}\simeq0.2$. They therefore appear sharper than the lens-free reference, whose effective collection numerical aperture is $\mathrm{NA}_{\rm ref}\simeq0.08$. This visual sharpening reflects the wider
angular spectrum collected by the lens-assisted measurement and is not used directly in the quantitative field-overlap comparison.

To evaluate the reconstructed complex fields, the reference and reconstructed
fields are first propagated numerically to the target plane and restricted to
their common spatial-frequency support, $\mathrm{NA}_{\rm c}\simeq0.08$. Consistent with
Eq.~\eqref{eq:complex_overlap}, we define the bandwidth-matched normalized
complex overlap
\begin{equation}
    \gamma_{K{\rm P}}
    =
    \frac{
        \langle E_{\rm ref}^{\rm c}
        |E_{\rm corr}^{(K),{\rm c}}\rangle_{\Omega}
    }{
        \|E_{\rm ref}^{\rm c}\|_{\Omega}
        \|E_{\rm corr}^{(K),{\rm c}}\|_{\Omega}
    },
    \label{eq:experimental_complex_overlap}
\end{equation}
and the corresponding field fidelity is
\begin{equation}
    F_{K{\rm P}}
    =
    |\gamma_{K{\rm P}}|^2.
    \label{eq:experimental_fidelity}
\end{equation}
Here, the superscript ${\rm c}$ denotes common-bandwidth filtering and
$\Omega$ is the illuminated target region. The 3-plate reconstruction
reaches $F_{\rm 3P}=0.98$ within a $\SI{3}{\milli\meter}$ ROI at the center of the illumination field. For comparison, the 1- and 2-plate models give $F_{\rm 1P}=0.84$ and $F_{\rm 2P}=0.90$, respectively.

It is noted that the experimental fidelity $F_{\rm 3P}=0.98$
is still smaller than the simulated value of 0.99 in
Sec.~\ref{sec:sphere}. We speculate that this reduction
primarily originates from inaccuracies in retrieving
$E_{\rm ref}$ and $E_{\rm out}$, particularly phase errors
in the dark regions blocked by the absorptive targets
(Figs.~\ref{Fig_ExpResult}(h)--(j)). Such errors may arise
from the Gerchberg--Saxton implementation in our system
with finite aperture~\cite{Yang1994}.

Additional plates could further reduce the model mismatch, but would increase the dimensionality and computational cost of the model construction.

\section{Discussions}
\label{sec:discussion}

\subsection{From principal-plane models to propagation-ready lens operators}
\label{sec:other_representations}

The coherent response of an imaging lens can be described at several levels of complexity. In the paraxial principal-plane model, an ideal lens is represented by a quadratic phase modulation at a single plane, together with propagation to and from that plane~\cite{GoodmanJosephW,BornWolf}. A pupil function extends this description by including the aperture and the complex pupil transmission for a given field point. Field-dependent pupil functions or spatially varying Zernike coefficients can describe aberrations over a wider field~\cite{Zheng2013a,Kaczorowski2016,Nam2022}, but they generally constitute a family of local models indexed by field position. They do not, by themselves, define a single global propagation operator for an arbitrary coherent field containing contributions from multiple object positions.

The present multi-plate representation preserves the propagation-based
structure of the principal-plane model while extending it beyond a single
phase plane. The lens operator is factorized into a sequence of effective
phase modulations interleaved with homogeneous-medium propagation, allowing
both the field-dependent phase and spatial deformation of the coherent field
to be reproduced. Cascaded phase planes have previously been used to implement
general spatial-mode transformations~\cite{Morizur2010,Labroille2014,Rocha2026}; here, their profiles and axial
positions are instead derived from the prescription of a specific physical
lens. The resulting model is a compact, propagation-ready operator that can be
applied efficiently to wave-optical imaging simulations and numerical
aberration correction.

Our modeling philosophy could also support adaptive optics
by providing an efficient propagation model for optimizing
physical correction elements~\cite{Morizur2010,Booth2007}. Notably,
our objective here extends beyond compensating selected
aberrations to ideal recovery of the full incident complex
field, through numerical reversal of optical propagation as in Fig.~\ref{Fig_Principle}.
This approach shares the wavefront-reversal principle of
optical phase conjugation~\cite{ShenBook}, while implementing
the backward propagation computationally.

The multi-plate representation reduces both storage and computational costs. For $N$ transverse samples, a dense transfer matrix requires $O(N^2)$ memory and operations per application, whereas a $K$-plate model requires $O(K N)$ memory and $O(K N\log N)$ operations using FFT-based propagation~\cite{Kozacki2016}. At $N=10^6$, the dense complex-double matrix occupies approximately $\SI{16}{\tera\byte}$.
Applying a dense lens operator
requires streaming $O(10^{13})$ bytes from memory, requiring runtime of $O(10^2$--$10^3)~\mathrm{s}$
even if sufficient RAM is available. Direct Rayleigh--Sommerfeld
integration through two refractive surfaces instead requires
$O(10^{12})$ kernel evaluations, corresponding to
$O(10^4$--$10^5)~\mathrm{s}$ on a desktop CPU. For comparison, the multi-plate model replaces these pairwise calculations
with a fixed sequence of FFT-based propagations~\cite{Kozacki2016} and phase
multiplications, where each plate takes $\SI{8}{\mega\byte}$ for its real-valued phase profile, permitting subsecond application per propagation step on comparable hardware. These runtime estimates are illustrative and depend on
implementation and sampling requirements.

\subsection{Model accuracy and extensions}
\label{sec:limitations}

The model accuracy depends on both the number of effective
plates and the accuracy of the lens prescription. Increasing
the plate number $K$ enlarges the class of representable field
transformations, at the cost of a more demanding optimization. In this work, the numerical comparisons between two and three plates,
together with the experimental comparison of 1-, 2-,
and 3-plate models, demonstrate the resulting improvement in complex-field
reconstruction. Larger $K$ may further extend the accessible FOV and AOV, but systematic optimization beyond three plates is not pursued here because of its computational cost~\footnote{Substantially enlarging the FOV at high AOV requires not only additional plates, but also curvature-induced position--momentum coupling missed by planar phase modulations. Theoretical and experimental extensions will be presented in a forthcoming publication.}.

Our multi-plate framework extends naturally to multi-element systems
by composing the effective operators of individual elements
with propagation between them. Uncertain inter-element
separations and relative poses can be included in the
experimental calibration.

Manufacturing tolerances, mounting-induced deformation, and
material uncertainties introduce departures from the nominal
prescription-derived response, which can accumulate in
multi-element assemblies. For an objective lens assembly,
a single effective correction plate may suffice when these
departures are weak and approximately described by a common
pupil-phase error. Its profile need not preserve rotational
symmetry and can be parameterized using low-order
two-dimensional Zernike modes, calibrated through the
feature-matching procedure of Sec.~\ref{sec:alignment}. The fitted profile provides an estimate of the combined residual phase error, whose imaging impact can be assessed by comparing reconstructions with and without the correction.
Stronger field dependence or polarization effects may require
additional correction planes or a vectorial description.

The effective operator is wavelength dependent.
Appendix~\ref{app:wavelength} presents a rescaling procedure that accounts for
the wavelength-dependent lens power, phase accumulation, and material
dispersion. For the plano-convex-lens example, the rescaled 3-plate
operator maintains a corrected field fidelity above $0.99$ over a spectral range of approximately $\SI{50}{\nano\meter}$ in the one-dimensional test. This result demonstrates that, for the system considered here, a model optimized at a single design wavelength can be extended to high-fidelity broadband imaging without repeating the full plate optimization at every wavelength.

The present treatment is scalar. A vectorial extension would retain the same
factorized structure, with each scalar phase plate replaced by a spatially
varying Jones operator acting on the transverse field components~\cite{BornWolf}. Propagation through each homogeneous medium could be
implemented efficiently by applying the angular-spectrum kernel~\cite{Kozacki2016} componentwise while enforcing Maxwell transversality, or directly using a
full-vector angular-spectrum operator~\cite{Song2025}.

\subsection{Summary and outlook}
\label{sec:summary}

We have developed a prescription-derived representation of a coherent imaging
lens as a sequence of effective phase plates separated by free propagation. The model converts standard lens-design data into a compact operator that captures the spatially and angularly varying lens response, supports efficient numerical back-propagation of arbitrary complex fields, and requires only low-dimensional \emph{in situ} alignment calibration. Beyond numerical aberration correction, composing these
compact operators could also provide an efficient framework
for coherent wavefront simulation in the design and
evaluation of multi-element imaging systems~\cite{Wyrowski2011,Ashcraft2023}.

Numerically, three phase plates maintain a corrected PSF fidelity above
$0.99$ over the evaluated field with $\SI{100}{\micro\meter}$ radius for an aspheric singlet at $\mathrm{NA}=0.5$. The uncorrected physical-lens response does not reach this fidelity even on axis. For a plano-convex singlet, the 3-plate model maintains a corrected PSF fidelity above $0.99$ for off-axis displacements up to approximately
$\SI{1.5}{\milli\meter}$ at $\mathrm{NA}=0.1$ and remains effective
numerically at $\mathrm{NA}=0.2$. Experimentally, it suppresses strong
aberrations over a $\SI{3}{\milli\meter}$ target field, producing a sharp reconstruction with a target-referred spatial bandwidth of $\mathrm{NA}\simeq0.2$. A bandwidth-matched comparison at the independently
validated $\mathrm{NA}\simeq0.08$ yields a normalized complex-field fidelity of
$0.98$, using only five calibrated pose parameters.

These results show that the multi-plate framework makes accurate numerical
back-propagation practical, transforming a strongly aberrated singlet into a
wide-field coherent imaging element whose response approaches that of an ideal
lens. Rather than relying on additional compensation optics, the method
preserves the spatial bandwidth collected by the singlet while removing
field-dependent distortions computationally. This separation of light
collection from aberration correction is particularly advantageous in
photon-limited measurements, where a singlet minimizes the number of optical
interfaces and the associated transmission loss, scattering, alignment
sensitivity, and system complexity. Combined with single-shot complex-field
measurements~\cite{Zhao2022b,Wang2022b,Huang2025a},
the approach offers a route toward single-shot, wide-field,
high-NA coherent imaging using simple, photon-efficient
collection optics.

\begin{acknowledgments}
We thank Kailin Tan and Yuzhuo Wang for helpful suggestions to the manuscript. This project is supported by National Key Research Program of China under Grant No. 2022YFA1404204, from Natural Science Foundation of Shanghai
under Grant No. 23dz2260100, and from the Shanghai Science and Technology Innovation Action Plan under the Grant No. 24LZ1400300.
\end{acknowledgments}

\appendix
\section{Single-shot complex-field retrieval with a precharacterized reference}
\label{app:holography}

As in Fig.~\ref{Fig_Principle}(b,c), the back-propagation-based numerical aberration correction requires precise measurement of the complex output field $\ket{E_{\rm out}}$. In inline holography, this field can often be recovered from a single intensity measurement by using a stable, precharacterized probe field as a reference. Let $\ket{E_{\mathrm{p}}}$ denote the stable probe field at the detection plane, and let $\ket{E_{\mathrm{s}}}$ denote the field change induced by a sample. The total output field and measured intensity are
\begin{equation}
    \ket{E_{\rm out}}
    =
    \ket{E_{\mathrm{p}}}
    +
    \ket{E_{\mathrm{s}}},
    \label{eq:singlE_shot_output}
\end{equation}
\begin{equation}
    I_{\rm out}
    =
    |E_{\mathrm{p}}|^2
    +
    |E_{\mathrm{s}}|^2
    +
    2\operatorname{Re}\!\left(E_{\mathrm{p}}^*E_{\mathrm{s}}\right),
    \label{eq:inline_interference}
\end{equation}
so that the known probe field provides a spatially resolved reference for the
sample-induced field.

The full measurement consists of three steps:
\begin{enumerate}[label=(\arabic*)]
    \item The stable probe field $\ket{E_{\mathrm{p}}}$ is
    precharacterized from a set of axially separated intensity measurements
    using multi-plane phase retrieval~\cite{Wang2022b}.

    \item In presence of sample perturbation, a single intensity frame
    $I_{\rm out}=|E_{\mathrm{p}}+E_{\mathrm{s}}|^2$ is recorded.

    \item The perturbation field $\ket{E_{\mathrm{s}}}$, and hence the complete output
    field $\ket{E_{\rm out}}$, is reconstructed by combining the measured
    intensity constraint with available \emph{a priori} information about the
    sample response~\cite{Wang2022b,Huang2025a}.
\end{enumerate}

The weak-perturbation condition
\begin{equation}
    |E_{\mathrm{s}}(x,y)|
    \ll
    |E_{\mathrm{p}}(x,y)|
    \label{eq:weak_sample_field}
\end{equation}
over the detection plane improves the stability of the phase retrieval by making the interference term in Eq.~\eqref{eq:inline_interference} dominant.

The perturbation represented by $\ket{E_{\mathrm{s}}}$ need not result from inserting a localized sample. More generally, it may describe any change relative to the precharacterized reference, including sample displacement or vibration, deformation, or a localized absorptive or dispersive response.

In the present proof-of-principle experiment, we do not rely on the single-shot inversion in steps (2) and (3) to evaluate the multi-plate model.
Instead, multi-plane intensity measurements are used to retrieve the relevant complex fields independently. This separates validation of
$U_{\rm eff}$ from the assumptions and convergence properties of a particular single-shot reconstruction algorithm~\cite{Huang2025a}.

For subsequent single-shot measurements, however, the lens operator and the field-retrieval problem are closely connected. A single intensity frame does not uniquely determine an arbitrary complex field. Stable reconstruction
of the field requires \emph{a priori} constraints on $|E_{\mathrm{s}}\rangle$. These constraints~\cite{Huang2025a} may include its spatial support, sparsity, expected
displacement or vibration mode, or the phase relation between the probe and sample-induced fields for predominantly absorptive or dispersive responses.

Importantly, many of these physical constraints are most naturally defined at
the sample plane rather than at the detection plane. For a candidate output
field $\ket{\widetilde E_{\rm out}}$, the corresponding sample-plane field is
obtained using the calibrated multi-plate operator,
\begin{equation}
    \ket{\widetilde E_{\rm in}}
    =
    U_{\rm eff}^{\dagger}
    \ket{\widetilde E_{\rm out}}.
    \label{eq:singlE_shot_backpropagation}
\end{equation}
The precharacterized probe is propagated to the same plane according to
\begin{equation}
    \ket{E_{{\mathrm{p}},\rm in}}
    =
    U_{\rm eff}^{\dagger}\ket{E_{\mathrm{p}}},
\end{equation}
so that the sample-plane perturbation can be evaluated as
\begin{equation}
    \ket{\widetilde E_{{\mathrm{s}},\rm in}}
    =
    \ket{\widetilde E_{\rm in}}
    -
    \ket{E_{{\mathrm{p}},\rm in}}.
    \label{eq:samplE_planE_perturbation}
\end{equation}
The sample-specific constraints can then be imposed directly on
$\ket{\widetilde E_{{\mathrm{s}},\rm in}}$, after which the field is propagated forward
and constrained by the measured intensity at the detection plane.

Thus, the {\it in situ} calibrated lens operator $U_{\rm eff}$ is useful not only for correcting
an independently measured output field, as in Sec.~\ref{sec:exp}, but also provides key support for single-shot
complex-field retrieval through efficient field transfer between the detection and sample planes in inline holography~\cite{Huang2025a}.

We finally note that for a fixed lens operator, an additive output-field error is transferred linearly as
$\ket{\delta E_{\rm in}}
=U_{\rm eff}^{\dagger}\ket{\delta E_{\rm out}}$.
For the lossless effective model restricted to retained
propagating modes, this operation preserves the field-error
norm. For imaging observables such as phase shift,
optical depth, spatial features, and spectroscopic phase angle of the samples~\cite{Huang2025a}, their uncertainties can also be assessed by propagating the
joint uncertainties of the probe and reconstructed
sample-induced fields. Known calibration structures or independently known atomic-response
properties~\cite{Huang2025a} provide additional consistency checks.

\section{Scalar propagation between refractive surfaces}
\label{app:rs}

The reference action of the physical lens is calculated by propagating the
Gaussian probes through its refractive surfaces. Within the scalar
approximation, propagation from an input surface $S_1$ to an output surface
$S_2$ through a homogeneous medium of refractive index $n_{\mathrm{m}}$ is evaluated
using the short-wavelength Rayleigh--Sommerfeld form~\cite{GoodmanJosephW},
\begin{equation}
    E({\bf r}_2)
    =
    \frac{1}{i\lambda_{\mathrm{m}}}
    \iint_{S_1}
    E({\bf r}_1)
    \frac{\exp(i k_{\mathrm{m}} R)}{R}
    \cos\theta_1
    \,\dd S_1,
    \label{eq:R-S}
\end{equation}
where
\begin{equation}
    R=|{\bf r}_2-{\bf r}_1|,
    \quad
    k_{\mathrm{m}}=\frac{2\pi n_{\mathrm{m}}}{\lambda_0},
    \quad
    \lambda_{\mathrm{m}}=\frac{\lambda_0}{n_{\mathrm{m}}}.
\end{equation}
Here, $\theta_1$ is the angle between the local normal to $S_1$ and the
propagation direction ${\bf r}_2-{\bf r}_1$.

Because each Gaussian probe remains localized on the refractive surfaces, the integration domain can be restricted to the region occupied by the probe, substantially reducing the numerical cost.
Notably, propagation between
closely spaced curved surfaces leads to rapid phase gradients. To improve numerical stability, we introduce a distant auxiliary plane and
factor the propagation into two successive steps that can be evaluated with more favorable numerical sampling.

\section{Multi-plate parameter data}
\label{app:params}

In this work, each singlet lens is decomposed into a plane-parallel glass
section and a curved refracting section. This decomposition simplifies model construction but is not
essential: the complete refractive element could instead be
represented by an optimized sequence of effective phase plates. Propagation through the
plane-parallel section is treated explicitly using the homogeneous-medium
propagator and therefore does not require an effective phase-plate representation. The effective phase plates are constructed only for the curved refracting section. Taking the boundary between the two sections as the plane $z=0$, the optimized parameter sets ${\bf q}_{\rm opt}$ for the Thorlabs AL2520H and LA1422 lenses
are listed in Tables~\ref{tb:AL3}--\ref{tb:AL2} and Tables~\ref{tb:LA3}--\ref{tb:LA1}, respectively.

For all models, the Zernike normalization radius of each phase plate is fixed at $a_j=D/2$, where $D$ is the diameter of the lens---$\SI{25}{\milli\meter}$ for AL2520H and $\SI{25.4}{\milli\meter}$ for LA1422. This choice only fixes the radial normalization of the Zernike basis; a different value of $a_j$ would correspond to a reparameterization of the associated Zernike coefficients.

\begin{table}[htbp]
\caption{Optimized 3-plate parameters for AL2520H.}
\label{tb:AL3}
\begin{ruledtabular}
\begin{tabular}{cccccc}
$j$ & $c_{j,2}$ & $c_{j,4}$ & $c_{j,6}$ & $c_{j,8}$ & $z_j$ \\
\hline
1 & $91.73$ & $-20.25$ & $24.47$ & $-33.28$ & $-16.97$~mm \\
2 & $-5075$ & $-631.6$ & $58.62$ & $-13.50$ & $-1.030$~mm \\
3 & $-4960$ & $659.5$ & $-10.65$ & $-0.5334$ & $3.740$~mm \\
\end{tabular}
\end{ruledtabular}
\end{table}

\begin{table}[htbp]
\caption{Optimized 2-plate parameters for AL2520H.}
\label{tb:AL2}
\begin{ruledtabular}
\begin{tabular}{cccccc}
$j$ & $c_{j,2}$ & $c_{j,4}$ & $c_{j,6}$ & $c_{j,8}$ & $z_j$ \\
\hline
1 & $-5085$ & $-635.4$ & $58.22$ & $-13.41$ & $-1.058$~mm \\
2 & $-4966$ & $660.7$ & $-9.411$ & $-0.4470$ & $3.750$~mm \\
\end{tabular}
\end{ruledtabular}
\end{table}

\begin{table}[htbp]
\caption{Optimized 3-plate parameters for LA1422.}
\label{tb:LA3}
\begin{ruledtabular}
\begin{tabular}{ccccc}
$j$ & $c_{j,2}$ & $c_{j,4}$ & $c_{j,6}$ & $z_j$ \\
\hline
1 & $233.0$ & $-0.2116$ & $1.544$ & $-53.06$~mm \\
2 & $-3420$ & $-209.0$ & $1.664$ & $-6.578$~mm \\
3 & $-2646$ & $-22.70$ & $-8.201$ & $11.87$~mm \\
\end{tabular}
\end{ruledtabular}
\end{table}

\begin{table}[htbp]
\caption{Optimized 2-plate parameters for LA1422.}
\label{tb:LA2}
\begin{ruledtabular}
\begin{tabular}{ccccc}
$j$ & $c_{j,2}$ & $c_{j,4}$ & $c_{j,6}$ & $z_j$ \\
\hline
1 & $188.9$ & $-193.1$ & $-85.86$ & $-36.97$~mm \\
2 & $-6355$ & $-733.8$ & $-126.5$ & $2.781$~mm \\
\end{tabular}
\end{ruledtabular}
\end{table}

\begin{table}[htbp]
\caption{Optimized 1-plate parameters for LA1422.}
\label{tb:LA1}
\begin{ruledtabular}
\begin{tabular}{ccccc}
$j$ & $c_{j,2}$ & $c_{j,4}$ & $c_{j,6}$ & $z_j$ \\
\hline
1 & $-6331$ & $-713.3$ & $-116.0$ & $3.159$~mm \\
\end{tabular}
\end{ruledtabular}
\end{table}

\section{Wavelength and refractive-index rescaling}
\label{app:wavelength}

The effective operator is constructed at a vacuum wavelength $\lambda$, for
which the refractive index of the lens material is $n=n(\lambda)$. We consider
its application at a nearby wavelength $\lambda'$, at which the lens index
becomes $n'=n(\lambda')$. The ambient refractive index is taken to be
$n_0=1$ and wavelength independent, while the input and output reference
planes remain at their original physical positions.

The optimized model contains two functionally distinct groups of phase plates.
The plates near the principal plane (PP) primarily reproduce the
position--angle mapping and the evolving spatial structure of the coherent
field, whereas the plate near the FFP mainly accounts for the residual
field-dependent phase. Although this separation is not mathematically unique,
it provides a useful basis for first-order wavelength rescaling.

We define
\begin{equation}
    \eta
    =
    \frac{\lambda'}{\lambda},
    \qquad
    \chi
    =
    \frac{\Phi(\lambda')}{\Phi(\lambda)},
    \label{eq:wavelength_power_ratios}
\end{equation}
where $\Phi(\lambda)$ is the paraxial optical power of the physical lens,
calculated from its wavelength-dependent prescription. In the same ambient
medium,
\begin{equation}
    \Phi(\lambda)
    =
    \frac{1}{f_{\rm eff}(\lambda)},
    \qquad
    \chi
    =
    \frac{f_{\rm eff}(\lambda)}
         {f_{\rm eff}(\lambda')},
\end{equation}
where $f_{\rm eff}$ is the effective focal length. For a thin singlet in air,
a useful approximation is
\begin{equation}
    \chi
    \simeq
    \frac{n'-1}{n-1}.
    \label{eq:thin_lens_power_scaling}
\end{equation}

We first consider the PP plates. A phase profile $\varphi(x,y)$ produces the
local transverse-wave-vector change
\begin{equation}
    \Delta{\bf k}_{\perp}
    =
    \nabla_{\perp}\varphi,
    \label{eq:phase_kick}
\end{equation}
and hence the paraxial angular deflection
\begin{equation}
    \Delta{\boldsymbol\theta}
    \simeq
    \frac{\nabla_{\perp}\varphi}{k_{\rm a}},
    \qquad
    k_{\rm a}
    =
    \frac{2\pi n_0}{\lambda},
    \label{eq:phase_angular_deflection}
\end{equation}
in the ambient medium. To reproduce the wavelength-dependent geometrical
deflection of the physical lens, the PP plates should satisfy
\begin{equation}
    \Delta{\boldsymbol\theta}'
    \simeq
    \chi\,
    \Delta{\boldsymbol\theta}.
\end{equation}
Since $k_{\rm a}'/k_{\rm a}=\lambda/\lambda'=1/\eta$, their phase profiles are
rescaled as
\begin{equation}
    \varphi_j'(x,y)
    \simeq
    \beta_{\rm PP}\varphi_j(x,y),
    \quad
    \beta_{\rm PP}
    =
    \frac{\chi}{\eta},
    \quad
    j\in\mathcal J_{\rm PP},
    \label{eq:principal_platE_scaling}
\end{equation}
where $\mathcal J_{\rm PP}$ denotes the set of plates near the principal
plane.

The FFP plate has a different role. Its optimized profile is dominated by the
residual field-dependent optical-path phase associated with the external
propagation geometry. Propagation through the plane-parallel glass section is
included explicitly in the corresponding homogeneous-medium propagator and is
therefore not absorbed into the FFP-plate profile. Writing this contribution
as
\begin{equation}
    \varphi_{\rm FFP}(x,y)
    =
    k_{\rm a}S_{\rm FFP}(x,y),
\end{equation}
where $S_{\rm FFP}$ is an effective path difference in the ambient medium,
gives the first-order scaling
\begin{equation}
    \varphi_j'(x,y)
    \simeq
    \beta_{\rm FFP}\varphi_j(x,y),
    \quad
    \beta_{\rm FFP}
    =
    \frac{1}{\eta},
    \quad
    j\in\mathcal J_{\rm FFP}.
    \label{eq:FFP_platE_scaling}
\end{equation}
The rescaled plate operators are therefore written as
\begin{equation}
    P_j(\lambda')
    =
    \exp\!\left[
        i\beta_j\varphi_j(x,y)
    \right],
    \qquad
    \beta_j
    =
    \frac{1}{\eta}
    \begin{cases}
        \chi, & j\in\mathcal J_{\rm PP},\\[1mm]
        1,    & j\in\mathcal J_{\rm FFP}.
    \end{cases}
    \label{eq:rescaled_plate}
\end{equation}

The propagation distances $\Delta z_j$ are physical separations and are not rescaled. Instead, each homogeneous-medium propagator is evaluated directly at $\lambda'$ using the refractive index of the corresponding medium. The approximate effective operator is therefore
\begin{equation}
\begin{split}
    U_{\rm eff}(\lambda')
    \simeq{}&
    U_{\mathrm{f}}\!\left(
        \Delta z_{K+1};
        n_{K+1}(\lambda'),
        \lambda'
    \right)\\
    &\times
    \prod_{j=1}^{K}
    \left[
        P_j(\lambda')
        U_{\mathrm{f}}\!\left(
            \Delta z_j;
            n_j(\lambda'),
            \lambda'
        \right)
    \right],
\end{split}
    \label{eq:wavelength_scaling}
\end{equation}
where the product is ordered with increasing $j$ from right to left. Here,
$n_j(\lambda')=n_0$ for propagation in the ambient medium and
$n_j(\lambda')=n'$ for propagation through the explicitly retained glass
section.

\begin{figure}[htbp]
    \centering
    \includegraphics[width=\columnwidth]{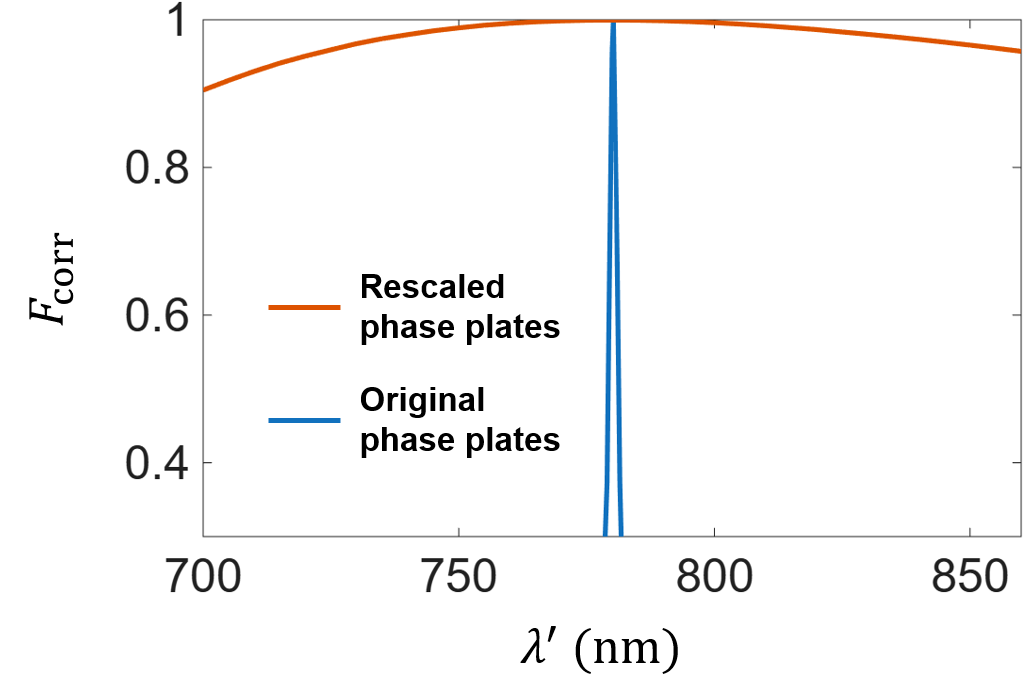}
    \caption{
    One-dimensional test of the wavelength rescaling for the LA1422
    3-plate model. The corrected field fidelity $F_{\rm corr}$ of the
    reconstructed one-dimensional speckle field is shown as a function of the
    evaluation wavelength $\lambda'$. The speckle field has a spatial-frequency
    support corresponding to $\mathrm{NA}=0.1$ and spans off-axis
    displacements $|d|\leq\SI{1.5}{\milli\meter}$. The blue curve is obtained
    with the phase-plate profiles unchanged from their design-wavelength
    values, whereas the red curve is obtained using the wavelength-rescaled
    operator in Eq.~\eqref{eq:wavelength_scaling}.
    }
    \label{Fig_Diff_Lambda}
\end{figure}

Equations~\eqref{eq:principal_platE_scaling} and
\eqref{eq:FFP_platE_scaling} provide a wavelength-dependent rescaling of the
effective operator without repeating the optimization in
Eq.~\eqref{eq:optimization_cost}. Because the LA1422 singlet and its
multi-plate representation are cylindrically symmetric, the rescaling acts on
radially symmetric phase profiles and isotropic propagation operators. As
discussed in Sec.~\ref{sec:search_reduction}, it is therefore sufficient to
test the rescaling using the corresponding effective one-dimensional model.

Figure~\ref{Fig_Diff_Lambda} presents such a test for the LA1422
plano-convex singlet, which is made of BK7 glass. The test uses one-dimensional speckle fields formed by coherent superpositions of Gaussian wave packets with random relative phases. Their transverse spatial frequencies span the range corresponding to $\mathrm{NA}=0.1$, while their center positions cover
off-axis displacements $|d|\leq\SI{1.5}{\milli\meter}$. The corrected field
fidelity $F_{\rm corr}$ of the reconstructed speckle fields remains above
$0.99$ over a wavelength range of approximately $\SI{50}{\nano\meter}$. This result verifies that the rescaled operator accounts effectively for the wavelength-dependent response of the BK7
singlet and supports high-fidelity broadband wide-field imaging without
repeating the plate optimization at each wavelength.

\bibliography{cas-refs}

\end{document}